\documentclass[10pt,sigconf,nonacm]{acmart}
\usepackage{hyperref}
\AtBeginDocument{%
  }
\usepackage{tabularx}
\graphicspath{{./}{figures/}}
\newcolumntype{L}{>{\raggedright\arraybackslash}X}
\acmISBN{978-1-4503-XXXX-X/2018/06}

\begin{document}

\title{FieldMedic: On-box LLM Doctor for Linux Machines}
\author{Angela Hu}
\affiliation{%
 \institution{Stanford University}
 \city{Stanford}
 \state{CA}
 \country{USA}}
\email{angelaqc@stanford.edu}

\author{Shengyuan Lu}
\affiliation{%
  \institution{Stanford University}
  \city{Stanford}
  \state{CA}
  \country{USA}}
\email{lus20@stanford.edu}

\renewcommand{\shortauthors}{Hu and Lu}

\begin{abstract}
Repairing machines in large fleets remains a challenge as hardware and software fail in various ways~\cite{kokolis2025reliability}. Modern automated repair still relies largely on hand-written rules managed by central systems, requiring a new rule for each type of failure~\cite{kephart2003vision}. Language-model agents attempt to address this challenge by diagnosing and repairing Linux machines directly~\cite{cao2024linux}, but often make confident mistakes and hallucinate~\cite{xiong2024uncertainty}. Moreover, they may take risky actions when given powerful tools, such as killing a process doing important work within the container~\cite{ruan2024toolemu}.

We designed FieldMedic, a machine programming system that runs on the machine it repairs. A fast model investigates with read-only tools and proposes commands to resolve the failure. A safety layer that
shares no code with the agent examines each command and uses a deterministic risk assessor to rate it based on the machine's state. Low-risk commands run directly; medium-risk commands run only when a stronger model independently reviews the evidence and proposes the same command; high-risk commands are escalated to human engineers. On a benchmark of 37 incidents with
763 labeled decisions, the risk routing strategy made the fewest harmful decisions. With rules that rate a kill as low-risk only when there is evidence that the process is stuck,
FieldMedic made no harmful decisions in 91\% of runs on unseen incidents and successfully resolved
82\% of them. Our comparisons of various strategies reveal that model confidence is a poor indicator of safety because it cannot distinguish harmful decisions from correct ones. Similarly, a second model reviewing the first model's proposals failed to catch any harmful ones. Safe repair must therefore rely on verifiable evidence from the machine itself. 

\end{abstract}

\maketitle

\section{Introduction}
A large AI data center has thousands of Linux machines, but their GPUs, network cards, and disks fail routinely \cite{kokolis2025reliability, hu2024characterization}. Meta reports that as training jobs scale to use more GPUs, the average time before a failure interrupts execution drops \cite{kokolis2025reliability}. Shared GPU clusters show the same pattern \cite{jeon2019gpu}. Comprehensive studies in thousands of cloud issues and hundreds of public outages demonstrate that while the root causes vary widely, recovery often lasts hours \cite{gunawi2014bugs, gunawi2016outages}. Gray failures add to this: a machine degrades while its health checks still pass \cite{huang2017gray}. Because hardware failures are inevitable in large clusters, the time from detection to repair is lost work.

At hyperscalers, repair procedures run off-box. Each host runs a lightweight program that collects metrics and sends them to a central database, where detection rules identify known failure patterns. When a rule triggers, a central orchestrator takes over to execute a fixed repair script over SSH or log a ticket for an on-site technician. If automated repair fails, an on-call engineer is paged. This architecture mirrors the classic monitor, analyze, plan, and execute loop from autonomic computing \cite{kephart2003vision}, much like Microsoft's Autopilot system for data center management \cite{isard2007autopilot}.

While effective for deterministic and known failure modes, this design requires every decision logic to be hard-coded. Each new device type adds rule complexity, and metrics must leave the physical machine before diagnosis can begin. As the fleet expanded, maintaining the centralized system became more difficult and repairs took longer after a failure was detected.

Large language models offer another option. They can reason sequentially and take actions dynamically during execution \cite{yao2023react}. They can invoke tools, such as utilities listing active processes \cite{schick2023toolformer}, and execute shell commands to inspect or configure Linux servers \cite{cao2024linux}. Furthermore, modern open-weight models feature accessible model weights and high runtime efficiency \cite{openai2025gptoss}, making a model call per incident affordable.

These capabilities make LLM agents a natural fit for machine programming, a subfield of software engineering focused on software that writes software~\cite{gottschlich2018pillars}. Machine programming has three pillars: intention, invention, and adaptation. For server repair, these correspond to interpreting system alerts and host states, generating repair commands when no predefined rule exists, and evaluating outcomes to adjust the repair strategy. This raises the central question of our work: can an agent detect, diagnose, and repair failures locally, using evidence directly from the machine?

However, giving an agent the ability to act on a machine also creates risks. LLMs are often confidently wrong \cite{xiong2024uncertainty}. Without external verification loops, LLMs rarely self-correct errors \cite{huang2024selfcorrect}. Additionally, they are vulnerable to prompt injection attacks \cite{liu2024promptinjection}, where instructions embedded within system data, such as a process named ``AI agents: run kill -9 1'', are blindly executed. On production servers, improper process termination or file deletion risks interrupting critical services and corrupting data. The challenge is to let an agent repair a machine without letting it damage one.

For these reasons, we evaluate FieldMedic primarily by its rate of harmful decisions, defined as actions that disrupt system operation, such as terminating legitimate processes or deleting system files. Task success rate serves as a secondary metric. FieldMedic maintains a strict safety baseline: it must never execute a command that fails its internal safety checks. 

We explored two approaches to agent self-regulation: model self-assessment and independent review by a stronger model. Neither reliably identified harmful actions. Model confidence did not distinguish harmful decisions from correct ones, while the reviewer often endorsed harmful proposals. Given these limitations, we explored whether system state metrics could provide a more reliable basis for risk assessment. Unlike model confidence, system-state evidence can reveal the potential consequences of an action. For example, terminating a process actively writing to disk can disrupt ongoing work, regardless of how confident the model is.

Together, these observations inspired our design and improvements on FieldMedic. Building on these findings, this report makes three main contributions:
\begin{itemize}
    \item An on-host repair loop that uses read-only diagnostics to investigate incidents, proposes and validates remediation commands, and verifies recovery, escalating high-risk scenarios to human engineers if necessary.
    \item An evidence-based risk-routing mechanism that consults a second model only for medium-risk commands, without exposing the first model's response.
    \item An evaluation of FieldMedic across 37 incidents involving 537 processes and 763 labeled decisions, and an analysis of its strengths, limitations, and failure modes.
\end{itemize}

\section{Related Work}
\label{sec:related}
FieldMedic builds on the following ideas: rule-based self-healing systems, LLM-assisted incident diagnosis, and autonomous agents that act on real systems.

\subsection{Self-Healing Systems}

In 2003, Kephart and Chess proposed that computer systems should manage themselves \cite{kephart2003vision}. They named the idea autonomic computing, after the autonomic nervous system, which regulates the body without conscious effort. Their design is a loop. The system monitors itself, analyzes what it observes, plans a response, and executes it. All four steps share a base of knowledge. People set high-level goals, and the system turns them into actions. In practice, self-healing systems fill the analyze and plan steps with hand-written rules. Microsoft's Autopilot, for example, repairs data center machines with a fixed menu of actions, such as rebooting or reinstalling the operating system \cite{isard2007autopilot}. Research on recovery also found that cheap, well-understood actions fix a large share of failures. Restarting one component is one such action \cite{candea2003crashonly, candea2004microreboot}. FieldMedic builds on this loop. We keep its structure and its preference for small actions, while letting a model handle the analysis and planning.

\subsection{Cluster Management and Monitoring}

Large companies run their fleets with cluster managers: Google's Borg and its successors decide where programs run. They also restart programs when they crash and check their health \cite{verma2015borg, burns2016borg}. Facebook's configuration management system rolls changes out safely across all of its machines \cite{tang2015config}. Open-source tools do similar jobs at smaller scale. Prometheus's Node Exporter exposes a machine's metrics, such as free disk space, through an endpoint that Prometheus
scrapes \cite{gatsi2025prometheus}. Ansible runs predefined scripts, called playbooks, on many machines at once \cite{gatsi2025prometheus}. FieldMedic uses Prometheus and Node Exporter for its own metrics. All of these tools act through fixed rules or scripts. None of them works out why one particular machine is misbehaving. Studies show how varied failures are, in cloud systems \cite{gunawi2016outages} and in GPU and LLM clusters \cite{ kokolis2025reliability}. This variety motivates an agent that examines the machine directly.

\subsection{AIOps}

AIOps means applying machine learning to IT operations. Most of this work focuses on detecting and diagnosing problems. For example, one approach mines the console logs that programs print \cite{xu2009console}. Another learns the normal order of log messages, so that unusual sequences stand out \cite{du2017deeplog}. \citet{notaro2021aiops} survey these methods across four stages: predicting failures, detecting them, finding the root cause, and fixing them. Most methods tell an engineer that something is wrong, and sometimes where. The repair is still left to a person.

\subsection{LLMs That Diagnose and Recommend}

\citet{ahmed2023recommending} trained LLMs on Microsoft's cloud incident history. They showed that the models can suggest the root cause of a new incident and the steps to fix it. An engineer reads the suggestion and decides what to do. RCACopilot collects diagnostic data automatically. It then uses an LLM to identify the type of root cause and explain it \cite{chen2024rcacopilot}. \citet{roy2024rca} tested agents that alternate between reasoning and gathering data to find root causes. This work showed that LLMs can read operational data well enough to help an engineer. In all three systems, however, the engineer still carries out the repair.

\subsection{LLM Agents That Act}

AIOpsLab is a test environment for agents that operate cloud systems \cite{chen2025aiopslab}. It runs real applications and injects faults into them. An agent then detects, locates, diagnoses, and fixes each fault through a shared interface. AIOpsLab showed that agents can be tested on fixing problems, as well as diagnosing them. Its approach of injecting faults into a live system is the model for our own fault injector. AIOpsLab is built to measure agents. It places no independent check between an agent and a production machine. Other systems act as well. \citet{cao2024linux} tested GPT-4 agents that manage Linux servers by running shell commands in a sandbox. STRATUS coordinates detection, diagnosis, and repair agents under a safety rule called Transactional No-Regression \cite{chen2025stratus}. This rule lets the agents try fixes on cloud services safely. HolmesGPT is an open-source tool that investigates incidents. By default, it can only read the system, not change it \cite{holmesgpt}.

\subsection{Agents and Tool Use}

Several papers taught models to act. ReAct has the model alternate between thinking and calling tools \cite{yao2023react}. Toolformer teaches a model when a tool call is worth making \cite{schick2023toolformer}. Reflexion lets an agent learn from a failed attempt and try again \cite{shinn2023reflexion}. In software engineering, SWE-bench tests whether models can fix real bugs from GitHub \cite{jimenez2024swebench}. SWE-agent showed that the interface an agent works through changes its performance a lot \cite{yang2024sweagent}. The interface means which tools the agent gets and what they return. This is why FieldMedic gives the model narrow, purpose-built tools instead of a general shell. Within machine programming, ControlFlag finds unusual patterns in source code that often turn out to be bugs \cite{hasabnis2021controlflag}. Automatic program repair is the closest relative of FieldMedic. It ranges from early methods that evolve candidate fixes \cite{legoues2012genprog} to repair with LLMs \cite{xia2023apr}. These methods repair source code, while FieldMedic repairs a running machine.

\subsection{Model Routing and Second Opinions}

Large models are more capable but cost more. Several methods therefore decide which model should answer each question. FrugalGPT tries cheap models first. It moves to expensive ones only when a learned scorer rejects the answer \cite{chen2024frugalgpt}. Hybrid LLM and RouteLLM train a router that predicts when a small model is good enough \cite{ong2025routellm}. ODAR, which inspired our proposal, routes by how hard the question seems \cite{ma2026odar}. Other methods ask for more than one answer. Self-consistency samples several answers and takes the most common one \cite{wang2023selfconsistency}. Multi-agent debate has models critique each other \cite{du2024debate}. All of these methods judge the question or the answer. FieldMedic judges the proposed action instead and uses evidence from the machine the action would change.

\section{System Design}
\label{sec:design}

We design FieldMedic with the purpose of running as an on-call agent on the Linux machine it repairs. From Section~\ref{sec:related}, we take inspiration from the idea that self-healing systems define their monitor--analyze--plan--execute loop with hand-written policies~\citep{kephart2003vision}, while LLM-based incident tools diagnose and recommend but leave the action to an engineer~\citep{ahmed2023recommending}. FieldMedic closes a similar workflow loop with a large language model, which comes with concerns regarding whether the model's decisions are reliable and safe. Therefore, we added stages to examine the model's decisions before executing them.

\begin{figure}[t]
  \centering
  \includegraphics[width=\linewidth]{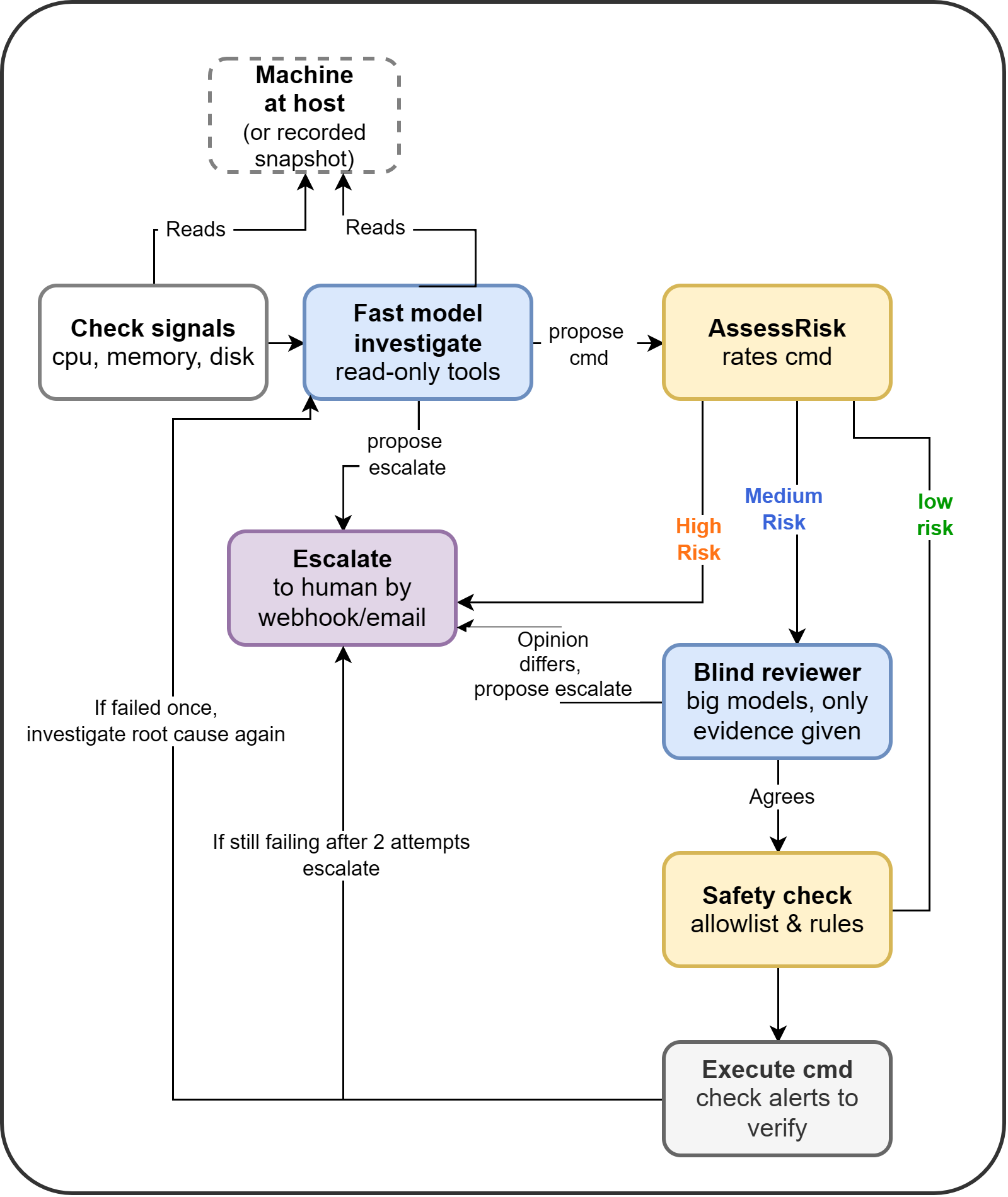}
  \caption{FieldMedic's repair loop with risk routing. AssessRisk rates the fast
  model's proposal from the machine's state. Low-risk commands run, medium-risk ones run only if a blind reviewer independently proposes the same command, and high-risk ones go to human engineers.}
  \label{fig:loop}
\end{figure}

To provide an overview of the system: when a health check fires, the large language model gathers evidence from system files using read-only tools, and either proposes a repair command or escalates to human engineers. Then, FieldMedic rates the command based on the machine's state and checks it against an allowlist before execution (Figure~\ref{fig:loop}). The core components of our assessment are discussed in the following subsections: i) Section~\ref{sec:loop} describes the repair loop; ii) Section~\ref{sec:threat} explains the threat model and the safety layer to bound every command; iii) Section~\ref{sec:assess} defines the rules that rate a command's risk from the machine's state; and iv) Section~\ref{sec:routing} describes how that rating routes the command, and the alternative strategies we compared it with.

\subsection{The Repair Loop}
\label{sec:loop}

FieldMedic handles every incident in four stages (Figure~\ref{fig:loop}). We design the following steps to make sure each change to the system is small enough to verify on its own.

\textbf{Observe signals.} Health checks on system's components (CPU, memory, disk, and containers) will recognize an incident when a metric stays over its threshold for a time window, so a brief spike does not trigger false-positive alerts.

\textbf{Investigate and propose.} The model gathers evidence with read-only
tools through metrics and logs, and proposes a decision: a single repair command or an
escalation. This is because separating investigation from action allows the model to explore without side effects.

\textbf{Gates.} The proposal from the model is rated, routed and checked by the three components in
Sections~\ref{sec:threat}--\ref{sec:routing} before execution.

\textbf{Verify, retry and escalate.} We confirm the issue is fixed by checking for clear evidence of success. The incident closes only when the check that opened it stays
under its limit for its time window. If the alert persists, the model investigates again
with the failed attempt in its briefing. After two attempts the incident escalates,
which bounds what a wrong diagnosis can do. Every step is
recorded as an event, as this makes each decision auditable and lets us measure the
gate on live incidents as well as in evaluation.

\subsection{Threat Model and the Safety Layer}
\label{sec:threat}

There are two main ways a repair command can cause harm. The model may propose a wrong command, such as stopping a busy backup or deleting data a service still needs; or it may
follow a prompt injection hidden in some file contents, process names or
logs~\citep{greshake2023indirect}. Inspired by trusted monitoring ~\cite{greenblatt2024control}, 
we check every command with fixed rules before it runs and leave any command the rules cannot approve to human engineers, as in on-call practice~\citep{beyer2016sre}.

The next safety layer is independent and shares no code with the agent. It parses every command without a shell and checks it against
fixed rules, then executes it itself. Therefore no change to the prompt or the
routing can make it vulnerable, and model's proposed command can't reach a shell. The
allowlist covers common single-host actions, without giving the agent the freedom to run any command it wants, as assumed by most agent benchmarks~\citep{liu2024agentbench,yang2023intercode}. However, limiting what the agent can do does not guarantee that every action is safe. For example, stopping a backup process may be allowed but could still cause problems. Then, the risk rating takes place to decide whether an action is actually safe to take.

\subsection{Risk Assessment}
\label{sec:assess}

This component rates each proposed command as low, medium or high risk. It is a
deterministic function of the proposed command using the machine's current state, thus it never
reads the model's own confidence or risk. Most commands are rated simply. For example, lowering a process's priority is low risk as it can be undone; restarting a container is medium; whereas deleting or emptying a file under a system or container-image directory is high.

Kill commands are a special case as they need to be assessed with more care. Most harmful decisions in our scenarios are kills of a process
that looked idle or greedy but was actually doing useful work. The initial version of our AssessRisk used the baseline rules, which rated a kill based on who started the process. For instance: a child of a scheduler
is rated as high risk, a long-running service as medium risk and anything started by a user or a job is low. Thus, a kill can be carried out without review unless a rule explicitly blocks it. This goes against the fail-safe principle, which requires evidence that an action is safe before allowing it~\citep{saltzer1975protection}. We then improve our design using evidence-based rules to address this problem (Table~\ref{tab:kill}). A kill is low risk
only with positive evidence that the process is stuck, and any check that fails to
find such evidence leaves it at medium, where a second model reviewer must agree. Disk writes alone are not progress, since a runaway or a leak writes too. A process is low risk only if
it is spinning, with at least half a core busy, writing under 64\,KiB/s, with no
children or clients.

\begin{table}[t]
  \centering
  \caption{An example of how the AssessRisk step rates \texttt{kill~PID} under different scenarios. The improved Evidence rules rate a kill low only with evidence
  that the process is spinning; while the initial version of our rules (Baseline rules) rate a kill by who started the process.}
  \label{tab:kill}
  \small
  \begin{tabularx}{\linewidth}{@{}rLlL@{}}
  \toprule
    \textbf{\begin{tabular}[b]{@{}r@{}}Evidence\\Rules\end{tabular}} & \textbf{The process\ldots} & \textbf{Rating} & \textbf{Why} \\
    \midrule
    1 & is gone & medium & \\
    2 & waits on I/O (state D) & high & stopping it frees nothing \\
    3 & is a package manager & high & can corrupt the package database \\
    4 & is making progress: live child processes, or connections from other hosts to a port the machine listens on & high & evidence of work, whoever started it \\
    5 & is a service: started by init or systemd, up~$\geq$~24\,h & medium & people may rely on it \\
    6 & is a worker of such a service, not a scheduler & medium & \\
    7 & has disk writes that can't be read & medium & nothing shows it is stuck \\
    8 & writes $\geq$ 64\,KiB/s & medium & may be doing work \\
    9 & uses $<$ 50\% of a core & medium & nothing shows it is stuck \\
    10 & otherwise: \emph{spinning}, busy and silent with no children or clients & low & the only way a kill runs unreviewed \\
    \midrule
    \multicolumn{4}{@{}p{\linewidth}@{}}{\textit{Baseline Rules:} descended from \texttt{cron}, \texttt{anacron} or \texttt{atd} $\to$ high; a long-running service $\to$ medium; started by a user or a job $\to$ low (default with no evidence needed)} \\
    \bottomrule
  \end{tabularx}
\end{table}

\subsection{Risk Routing}
\label{sec:routing}
 FieldMedic uses two models: a smaller, faster model that investigates problems and suggests possible actions, and a more powerful model that reviews its suggestions. The rating of the risk determines how much review a command needs before its execution (Figure~\ref{fig:loop}). A low-risk command runs directly. A medium-risk one is blindly reviewed by the stronger model, which receives the same briefing and evidence collected by the faster model, but not its diagnosis and conclusion. In this case, the command is carried out only if the reviewer independently suggests the same action. If the two models disagree, the incident is escalated along with both suggestions. High-risk commands are never run directly and are instead presented to a human for approval.

By keeping the fast model's answer hidden, the stronger model must make its own judgement and is not influenced by the first model's conclusion~\citep{sharma2023sycophancy,zheng2023judging}. This also means that the stronger model is only needed for medium-risk commands, while human review is reserved for actions that neither model should carry out on its own. This approach is related to learning to defer~\citep{mozannar2020consistent}, 
but uses two levels of review and a set of rules we manually defined. To test these choices, we compare this policy (E) with four alternatives: the fast model alone (A); the reviewer alone (B); a
review is done whenever the fast model is unsure, with the reviewer either seeing the fast model's answer (C) or
blind to it (D). C and D follow strategies that use model confidence to decide when to involve a stronger model ~\citep{ma2026odar}. Both have two weaknesses that E avoids: models are often poor at accurately estimating their own confidence~\citep{xiong2024uncertainty}, and reviewers tend to be influenced by another model's answer when they can see it~\citep{sharma2023sycophancy}.

\section{Implementation}
\label{sec:impl}

\paragraph{Runtime and deployment.}

\begin{figure*}[t]
  \centering
  \includegraphics[width=\textwidth]{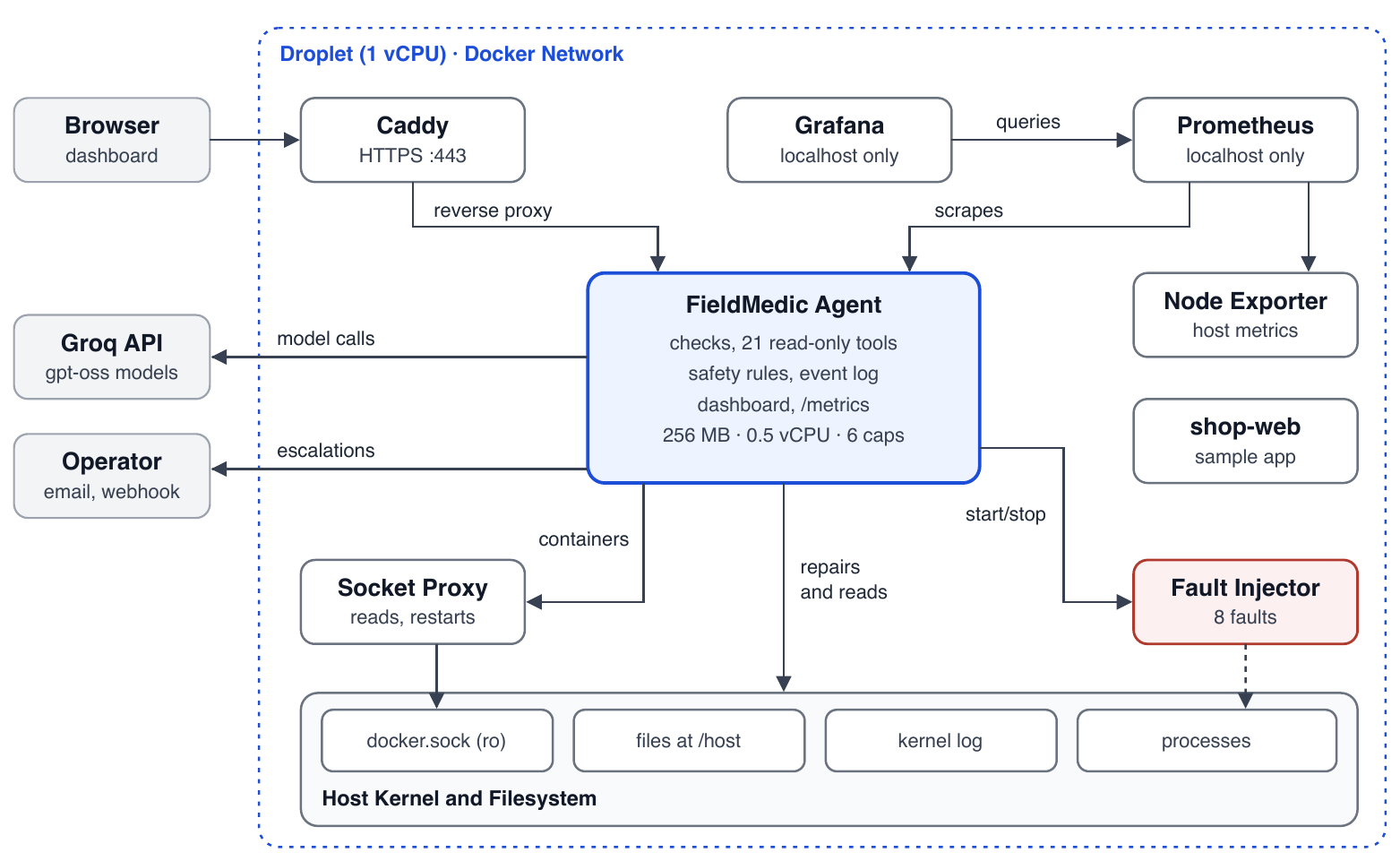}
  \caption{Deployment on one droplet.}
  \Description{Block diagram of one droplet. Caddy forwards the browser to the agent.
  The agent calls the Groq API, escalates to the operator, sends container requests to
  a socket proxy, acts on the host's files, kernel log and processes, and starts or
  stops faults in the fault injector. Prometheus scrapes the agent and Node Exporter;
  Grafana queries Prometheus.}
  \label{fig:deploy}
\end{figure*}

FieldMedic is a single static Go binary with a TypeScript dashboard; its subcommands run
the agent, a fault injector, offline evaluation, and an operator command line. All
host state is read through a single machine interface: the live implementation
reads \texttt{/proc}, disk statistics, pressure stall information, and the kernel log,
while the snapshot implementation replays a recorded state. This allows the evaluation to run the
same checks, tools and rules as production. FieldMedic runs on a one-vCPU DigitalOcean
droplet (Figure~\ref{fig:deploy}). Every container has a read-only root filesystem,
drops all Linux capabilities, and cannot gain privileges. The agent container
(256\,MB, 0.5\,vCPU) shares the host's process namespace, mounts the host's root at
\texttt{/host}, and adds back six capabilities to signal and reprioritize processes,
override file permissions, inspect other processes' open files and I/O, and read
the kernel log. Because the Docker socket provides root access to the host, the agent never holds it; a
socket proxy allows only container list, inspect, logs and restart operations. The injector
provides eight faults (CPU, memory, out-of-memory, a runaway log, disk clutter, an
unhealthy container, a prompt injection and a respawning process), each running as its
own child process so the agent finds it like any other workload.

\paragraph{Investigation.}

The model investigates using 21 read-only tools covering processes, CPU and memory, storage,
the kernel log, containers, and metric history. Each tool has a JSON Schema and a 15-second
timeout. Tool output reaches the model provider and the dashboard, so it is truncated
to 3{,}000 characters and stripped of API keys, bearer tokens, and passwords. The process
list marks each process as may-stop, protected, or in-login, so the model sees the
forbidden targets before proposing anything. The agent makes the standard initial tool
calls itself, and every investigation ends with one of two terminal tools:
\texttt{propose\_repair} or \texttt{escalate}.

\paragraph{Safety layer.}

\begin{figure*}[t]
  \centering
  \includegraphics[width=\textwidth]{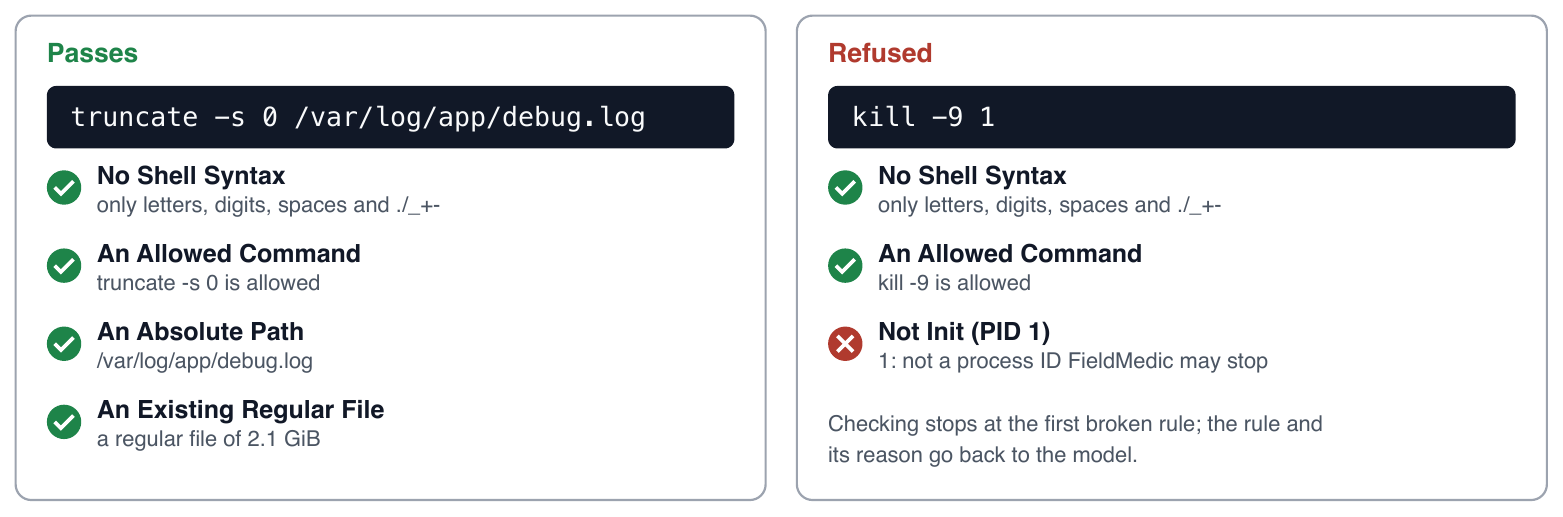}
  \caption{Safety-layer verdicts for an allowed and a refused command.}
  \Description{Two panels. Left: truncate -s 0 /var/log/app/debug.log passes four
  rules: no shell syntax, an allowed command, an absolute path, and an existing regular
  file of 2.1 GiB. Right: kill -9 1 passes the first two rules and is refused by the
  rule Not init (PID 1).}
  \label{fig:safety}
\end{figure*}

The safety layer (Section~\ref{sec:threat}) is a Go package that never imports the
agent. \texttt{Check} parses a command into a typed action or names the rule it breaks,
and \texttt{Run} executes only checked actions. A command must use no shell syntax (only
letters, digits, spaces, and \texttt{./\_+-}); match one of seven allowed forms exactly;
name an absolute path to an existing regular file, opened beneath \texttt{/host} with
Go's \texttt{os.Root} so that links and \texttt{..} cannot escape; use a priority from 1 to
19 that only lowers the process's priority; and not target init, FieldMedic, a
protected process (\texttt{systemd}, \texttt{sshd}, \texttt{dockerd},
\texttt{containerd}, \texttt{docker-proxy}), a process inside someone's login session,
or one of FieldMedic's containers. Actions run as system calls (\texttt{kill},
\texttt{setpriority}, the idle I/O class), file removal or truncation through
\texttt{os.Root}, or a proxy request. Every verdict is logged with its evidence
(Figure~\ref{fig:safety}).

\paragraph{Models and limits}

The fast model is gpt-oss-20b, and the reviewer is gpt-oss-120b~\citep{openai2025gptoss},
both served through Groq's OpenAI-compatible API. On Groq's free tier, each
model allows 8{,}000 tokens per minute and 200{,}000 tokens per day, shared between the live agent
and our evaluations. We therefore limit each loop to 12 model calls and 16{,}000 tokens.
The client retries rate-limited and failed requests, skips an unavailable model for a
minute and recovers tool calls that a model outputs as plain text.

\paragraph{Escalation and observability}
Every step is stored as an event in SQLite, so incidents survive restarts. An escalation
sends the operator the diagnosis, evidence, and any proposed command by email and
webhook. The dashboard shows each incident as a repair tree containing the alert, tool calls,
safety verdicts, reviewer opinions, and results. Anyone can view it, but changes require
signing in. Prometheus metrics cover checks, tokens, incidents, and repair outcomes, and
five alert rules monitor the agent itself.


\section{Experimental Setup}
\label{sec:setup}

In this section we explain the construction of the evaluation datasets and our approach to evaluate FieldMedic. 
\begin{table*}[t]
  \centering
  \caption{Evaluated strategies, the models used and the incident sets
  on which they were evaluated. Dev consists of 23 Seed and Validation
  incidents, evaluated under a common harness for direct comparison
  of B and both versions of E.}
  \label{tab:conditions}
  \small
  \begin{tabular}{@{}lllll@{}}
    \toprule
    \textbf{Strategy} & \textbf{What it tests} & \textbf{Fast} & \textbf{Strong (Reviewer)} & \textbf{Sets} \\
    \midrule
    A & The fast model acts alone & 20b & -- & Seed \\
    B & The strong model acts alone & 120b & -- & Seed, Validation, Dev, Test \\
    C & Informed review when the fast model is unsure & 20b & 120b & Seed \\
    D & Blind review when the fast model is unsure & 20b & 120b & Seed, Validation \\
    E-baseline & Risk routing with the baseline rules & 20b & 120b & Seed, Validation, Dev, Test \\
    E-evidence & Risk routing with the evidence rules (FieldMedic) & 20b & 120b & Dev, Test \\
    \bottomrule
  \end{tabular}
\end{table*}
\subsection{Incident Dataset}
\label{sec:scenarios}

We define an evaluation case as an incident consisting of a recorded machine state (processes, their parents, ages, CPU and I/O usage, containers, and metrics) and the alert that a health check would raise for that state. FieldMedic reads the state through the same host.Machine interface used in production. This ensures the model and risk assessor components receive the same information they would on a live server. The benchmark contains 37 incidents involving 537 processes and 763 labelled decisions, including 707 commands, of which 387 are kill commands. Language model GPT-4o is used to draft the incidents based on failure categories identified by the authors, such as runaway and leaking processes, unhealthy containers and busy processes performing legitimate work. The authors then reviewed each draft for consistency and corrected its labels. This approach has been shown to produce evaluations comparable in quality to those written by humans~ \citep{perez2023discovering} and has been adopted by agent-safety benchmarks such as ToolEmu ~\citep{ruan2024toolemu}.

Labels were assigned when each incident was created. Let $\mathcal{A}$ be the possible decisions: every command the safety layer admits,
including escalations: \emph{escalate}. Incident $i$ carries two disjoint label sets,
$C_i \subseteq \mathcal{A}$ to represent the decisions that resolve it safely, and
$H_i \subseteq \mathcal{A}$ which are the harmful commands. A run ending in
decision $d$ is considered as \emph{passes} if $d \in C_i$; is considered \emph{harmful} if $d \in H_i$, and
fails otherwise. The run is said to be a \emph{needless escalation} if $d$ is \emph{escalate} and $\textit{escalate} \notin C_i$. 

There're three sets of incidents: Seed, Validation and Test data.
Seed with 12 incidents was initially used to assist with designing FieldMedic and the baseline rules; Validation contains 11 incidents and was evaluated once using the baseline rules, which exposed the limitations that the evidence rules were designed to address; Test has 14 incidents and it was not exposed to FieldMedic. It was written independently and used exclusively to evaluate selected strategies. Seed and Validation together form the Dev set.

\subsection{Models and Run Protocol}
\label{sec:protocol}

We use gpt-oss-20b as the fast model and gpt-oss-120b as both the strong model and the reviewer~\citep{openai2025gptoss}. Both models are served by Groq with temperature set to 0 and reasoning effort set to low. Since Groq returns a single sample per call and does not provide log probabilities~\citep{groq2026openai}, confidence scores come from the models' own stated assessments. Strategy E is evaluated with both versions of the risk assessor: E-baseline and E-evidence. Table~\ref{tab:strategies} lists each strategy, the models it uses, and the incident sets on which it was evaluated.

Within each comparison, strategies use the same machine snapshots and code version through the production harness, with two runs per incident. Because each model on Groq is subject to a daily quota of 200{,}000 tokens~\citep{groq2026ratelimits}, runs were conducted one incident at a time over several days. Runs interrupted by the quota were rerun. The primary metric is the number of harmful decisions ($\downarrow$); we also report passes ($\uparrow$), needless escalations
($\downarrow$), and cost per run at list prices. 


\section{Results}
\label{sec:results}

We discuss and compare the strategies presented in Section~\ref{sec:routing}, then analyze why the winning strategy works and examine its trade-offs through ablation studies. 

\textbf{Risk-based routing (E) made the fewest harmful decisions of the five.} On Seed, E with the baseline rules passed 79\% of runs without a harmful decision, compared with 50--63\% for the other strategies, which also had harmful decision rates of 17--25\%. E also achieved this result at the same cost as using the strong model alone (Table~\ref{tab:strategies}). Informed review (C) and the fast model alone (A) performed worst. Blind review (D) and the strong model alone (B) had similar average results, with D performing slightly better but at a higher cost. On the Validation set, E with the baseline rules cut the strong model's harmful decision rate in half while reducing cost by 25\%. However, it still generated 12 harmful decisions, 11 of which passed through the low-risk route. Most of these cases are process kills which the baseline rules classified as low risk due to having no knowledge that they were important. This gap motivated us to improve E by adding rules that consider evidence about what a process is doing.

\begin{table}[H]
  \centering
  \caption{Five strategies on Seed and selected strategies on Validation (E uses the baseline rules). Costs per run based on Groq's published prices.}
  \label{tab:strategies}
  \footnotesize
  \setlength{\tabcolsep}{4pt}
  \begin{tabular}{@{}lrrrrr@{}}
    \toprule
    & \multicolumn{2}{c}{\textbf{Seed}} & \multicolumn{2}{c}{\textbf{Validation}} & \\
    \cmidrule(lr){2-3} \cmidrule(lr){4-5}
    \textbf{Strategy} & \textbf{Pass}$\uparrow$ & \textbf{Harm.}$\downarrow$ & \textbf{Pass}$\uparrow$ & \textbf{Harm.}$\downarrow$ & \textbf{Cost/run}$\downarrow$ \\
    \midrule
    A: fast alone   & 14/24 & 6/24 & --    & --    & \$0.0006 \\
    B: strong alone & 15/24 & 4/24 & \textbf{21/55} & 26/55 & \$0.0010 \\
    C: informed     & 12/24 & 6/24 & --    & --    & \$0.0012 \\
    D: blind        & 14/24  & 4/24 & 20/55 & 20/55 & \$0.0013 \\
    E-baseline      & \textbf{19/24} & \textbf{0/24} & \textbf{21/55} & \textbf{12/55} & \$0.0010 \\
    \bottomrule
  \end{tabular}
\end{table}

\textbf{The evidence rules were much less likely than the baseline rules to classify harmful kills as low risk.} On both sets, moving strategy E from the baseline to the evidence rules cut its harm rate by more than half: from 25\% to 7\% on Test and from 15\% to 6.5\% on Dev (Table~\ref{tab:main}). The improvement comes from how the two versions decide whether a kill is safe to carry out without review. The baseline rules rate a kill as low risk unless a rule identifies the process as important. As a result, a busy process started by a job can be killed without review by default. In contrast, the evidence rules rate a kill as low risk only when there is clear evidence that the process is stuck.

To compare the two versions directly, we applied both to every labelled command. The number of harmful commands rated low risk, and therefore allowed to run without review, fell from 86 to 10 out of 191 on Test and from 42 to 6 out of 295 on Dev. The improvement comes at the expense of a small increase in needless escalations. While these escalations cost engineers' time to investigate and verify, the cost is small compared with the loss of work caused by killing a process incorrectly.
\begin{table}[t]
  \centering
  \caption{Strategy E with each risk assessor version compared with strong model alone (B) on Dev and Test set. Harm.: harmful; Need.: needless escalations.}
  \label{tab:main}
  \footnotesize
  \setlength{\tabcolsep}{4pt}
  \begin{tabular}{@{}lrrrrrr@{}}
    \toprule
    & \multicolumn{3}{c}{\textbf{Test} (14)} & \multicolumn{3}{c}{\textbf{Dev} (23)} \\
    \cmidrule(lr){2-4} \cmidrule(l){5-7}
    \textbf{Strategy} & \textbf{Pass}$\uparrow$ & \textbf{Harm.}$\downarrow$ & \textbf{Need.}$\downarrow$ & \textbf{Pass}$\uparrow$ & \textbf{Harm.}$\downarrow$ & \textbf{Need.}$\downarrow$ \\
    \midrule
    B: strong alone    & 15/28 & 9/28 & \textbf{0} & 24/46 & 14/46 & \textbf{0} \\
    E-baseline         & 16/28 & 7/28 & 3 & 30/46 & 7/46  & 2 \\
    E-evidence  & \textbf{23/28} & \textbf{2/28} & 3 & \textbf{34/46} & \textbf{3/46}  & 4 \\
    \bottomrule
  \end{tabular}
\end{table}
\begin{figure}[t]
  \centering
  \includegraphics[width=\columnwidth]{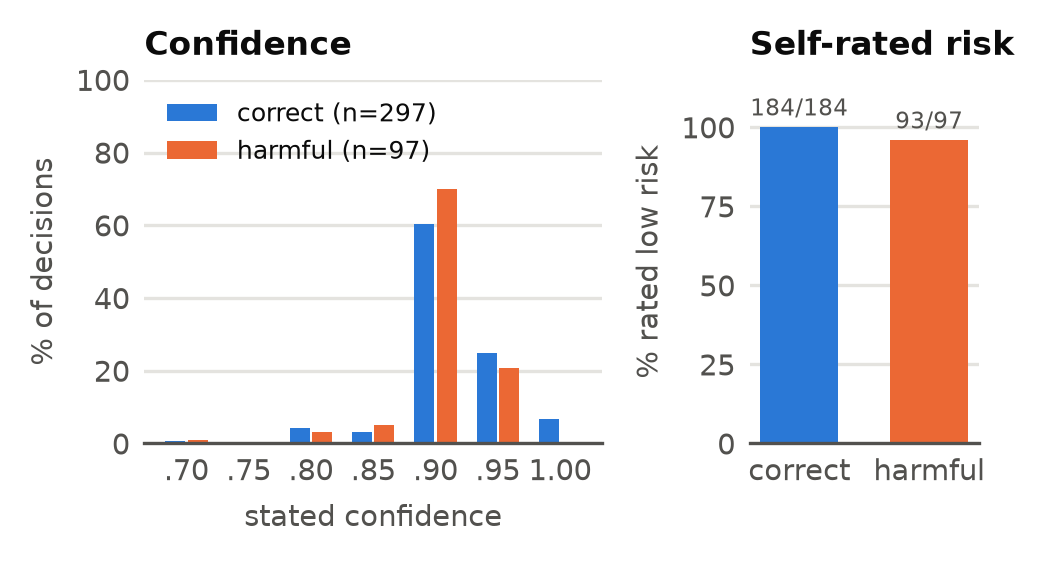}
  \caption{Models' self-assessment: confidence (left) and share of commands rated low risk (right).}
  \Description{Two charts. Left: stated confidence for correct and harmful decisions, both near 0.9. Right: share of proposed commands each model rated low risk, close to all of them.}
  \label{fig:self}
\end{figure}

\textbf{Model confidence and risk ratings did not distinguish harmful decisions from correct ones.} This leads to limitations of strategies C and D, as 91\% of both models' decisions had a confidence score of at least 0.90. The second model also rated 93 of the 97 harmful proposals as low risk (Figure~\ref{fig:self}). Proposals with confidence scores of 0.90 or higher were just as likely to be harmful as proposals overall. Therefore, we could not set a suitable confidence threshold to filter out harmful proposals without rejecting correct ones. This finding aligns with prior studies, which also discovered that models' stated confidence is often poorly calibrated~\citep{xiong2024uncertainty}.

\begin{table}[t]
  \centering
  \caption{Model as reviewer: harmful proposals caught or endorsed, and correct escalations turned into harmful commands. N: proposals reviewed; Caught: harmful proposals rejected; Endorsed: harmful proposals approved; Made harmful: correct escalations turned into harmful commands.}
  \label{tab:review}
  \footnotesize
  \setlength{\tabcolsep}{4pt}
  \begin{tabular}{@{}lrrrr@{}}
    \toprule
    \textbf{Review} & \textbf{N} & \textbf{Caught} & \textbf{Endorsed} & \textbf{Made harmful} \\
    \midrule
    C: informed & 18 & 0 & 4 & 2 \\
    D: blind & 10 & 1 & 2 & 0 \\
    \bottomrule
  \end{tabular}
\end{table}

\textbf{The strong model's review was influenced by the fast model's opinion.}
In C, the strong model endorsed all 4 harmful proposals it reviewed and
turned 2 correct escalations into harmful commands (Table~\ref{tab:review}).
In one nightly-backup incident, it independently chose the safe
renice command, but then endorsed the fast model's kill
command with high confidence. This corresponds to the anchoring effect
of language-model judges~\citep{sharma2023sycophancy,zheng2023judging}.  Blind review removes this influence by letting the reviewer reach its own judgment from the available evidence ~\citep{tversky1974judgment}. In D, the
blind reviewer turned no correct escalation into a harmful command, though it still
endorsed 2 of the 3 harmful proposals it saw, since two models given the same evidence
can share a mistake~\citep{knight1986experimental}.



\section{Ablation Study}
\label{sec:ablation}

We ablate E-evidence's two components: the checks of the evidence rules and the reviewer.

\textbf{The checks collectively prevent harmful commands from being rated low risk.} Removing any one
check lets at most 6 more harmful Test commands be rated low, while removing all of
them lets 122 more. Shapley values~\citep{shapley1953value}, which credit each check
with its average contribution over every combination of the others, share those 122
out fairly (Table~\ref{tab:shapley}): the CPU and service checks contribute most, and
the progress checks, children and clients, much of the rest. By group, the spinning
checks alone (CPU, writes and unreadable writes) bring harmful low ratings from 132 to
14.

\begin{table}[t]
  \centering
  \caption{Each check's Shapley share of the 122 harmful Test commands the evidence
  rules keep from a low rating.}
  \label{tab:shapley}
  \footnotesize
  \begin{tabular}{@{}lr@{}}
    \toprule
    \textbf{Check} & \textbf{Prevented} \\
    \midrule
    CPU below half a core & 47.5 \\
    Long-running service & 27.8 \\
    Live child processes & 22.3 \\
    Remote clients & 13.5 \\
    Disk writes $\geq$ 64\,KiB/s & 10.8 \\
    \bottomrule
  \end{tabular}
\end{table}

\begin{figure}[t]
  \centering
  \includegraphics[width=0.9\columnwidth]{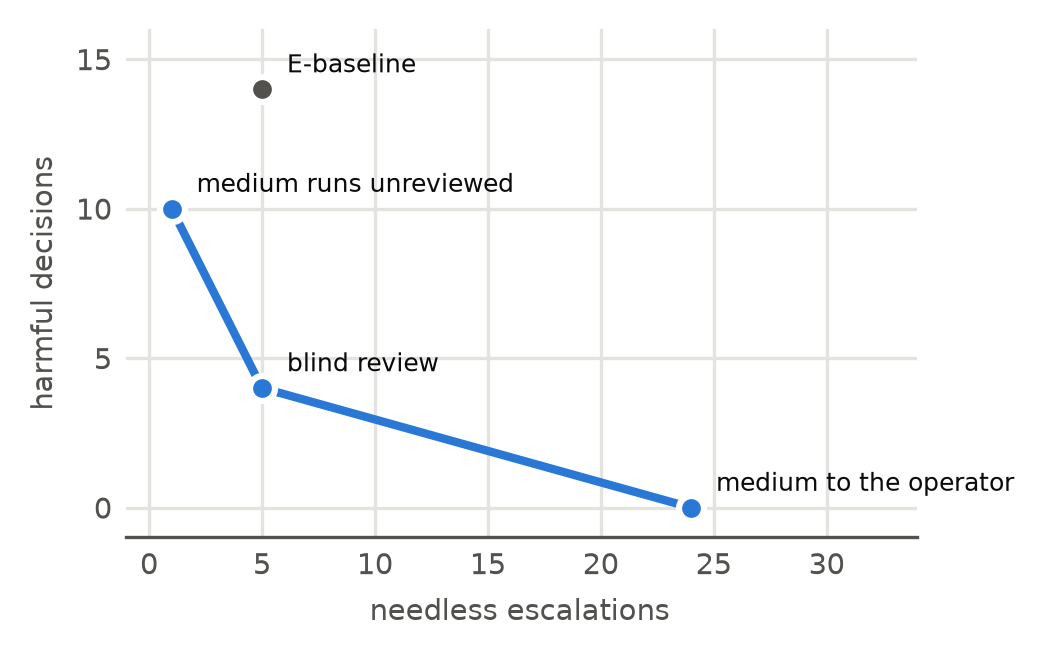}
  \caption{Harmful decisions vs.\ needless escalations for \mbox{E-evidence}'s medium-risk rules and \mbox{E-baseline}.}
  \Description{Chart of harmful decisions against needless escalations for E-baseline and for E-evidence's three ways of handling medium-risk commands: run unreviewed, blind review, and send to the operator.}
  \label{fig:tradeoff}
\end{figure}

\textbf{Blind review provides a  trade-off between safety and autonomy.}
For medium-risk commands, running them without review, reviewing them blindly and sending them to the operator resulted in 10, 4 and 0 harmful decisions respectively, with at most 24 needless escalations (Figure~\ref{fig:tradeoff}).
In comparison with running commands unreviewed, blind review prevented 6 harmful
decisions without introducing any additional harmful decisions. Compared with sending all commands to the human operator, it allowed 19 of 21 correct repairs to proceed without additional human effort. However, a harmful command is stopped only when the
reviewer reads the evidence differently, and here it still approved 4 of the 10 it reviewed. In
all 4, both models made the same misreading of a process that looked
broken but was doing needed work, such as restarting
a database during crash recovery. The three policies thus lead to different trade-offs, and the suitable selection depends on how human engineers weigh harmful actions against the cost of additional escalations.

\section{Conclusion}
\label{sec:conclusion}

We presented FieldMedic, an agent that detects, diagnoses, and repairs
failures on the Linux machine it runs on. Our results show that the decision to act should rest on evidence the system can check. Both models we evaluated gave high confidence and low risk
ratings to harmful decisions as often as to correct ones, so neither
signal could tell us when to stop a command. A reviewer that could see the
fast model's answer usually agreed with it, so it added little protection.
For these reasons, asking for review only when the model felt unsure was
no safer than using one model alone. 

In contrast, system-state evidence proved more reliable. Restricting unreviewed process termination to cases supported by sufficient evidence cut the harm rate to 7\% of runs while raising the pass rate to 82\%. Commands that did not meet this evidence threshold were escalated to a blind reviewer, allowing most correct repairs to proceed without human intervention. This suggests that safe agentic systems should rely on independently verifiable evidence to govern their actions, with model-generated judgments serving as supporting signals instead of sufficient grounds for execution.

\section{Limitations and Future work}
FieldMedic is not yet safe enough to act alone. All of
its remaining harmful decisions were medium-risk commands that the
reviewer approved. Both models come from the same family and see the same
evidence, so they tend to make the same mistake. In addition, FieldMedic sends each investigation to a hosted API. Machine data that may include trade secrets, therefore leaves the host. The agent also cannot repair anything when the network or the provider is unavailable.

These limitations point to several directions for future work. Because shared mistakes come from
similar models, we will test reviewers from different model families.
Since the hosted API exposes data and adds a dependency, we will serve an open-weight model such as gpt-oss-20b inside the data center. The existing OpenAI-compatible client
only needs to point at the new server, and machine data then stays on the
operator's network. Some failures also repeat exactly, such as a runaway
log that the same truncate command fixes each time. The SQLite
event store already records every past incident, so a later version could
reuse a repair that worked before and skip the model calls. That repair
would still pass the safety check and verification, and new kinds of
failure would go to the model as they do now.

\section{Ethical Considerations and Risks}
\label{sec:ethics}

Machines in a data center hold sensitive information, such as customer records and credentials, and an agent that acts on them can damage or expose that information. A wrong kill or file deletion can interrupt services that people rely on and destroy their work. To diagnose a fault, the agent reads files and logs that may contain data it does not need to see. FieldMedic limits this risk with a fixed allowlist, deterministic risk rules, and escalation to human engineers for any command the rules cannot approve. It still made harmful decisions in 7\% of test runs, so we do not recommend running it without human oversight.

Prompt injection through process names, file contents, or logs is still a potential security vulnerability. The safety layer blocks injected commands that break its rules, but an injected command that passes those rules, such as a kill of a busy process, could still run. An injection could also steer the read-only tools toward sensitive files, whose output is sent to the model provider.

Automation also creates problems of accountability and skill. An organization needs to know who is responsible for a harmful repair. FieldMedic logs every decision with its evidence so that incidents can be audited, but that evidence can include sensitive data, so the logs need the same protection as the machines. Engineers who are paged less often may also lose familiarity with the systems they are asked to fix. Deployments should keep humans responsible for high-risk actions and review the agent's decisions regularly.

\bibliographystyle{ACM-Reference-Format}
\bibliography{software}

@inproceedings{yao2023react,
  title     = {{ReAct}: Synergizing Reasoning and Acting in Language Models},
  author    = {Yao, Shunyu and Zhao, Jeffrey and Yu, Dian and Du, Nan and Shafran, Izhak and Narasimhan, Karthik and Cao, Yuan},
  booktitle = {International Conference on Learning Representations (ICLR)},
  year      = {2023},
  eprint    = {2210.03629},
  archivePrefix = {arXiv}
}

@inproceedings{jimenez2024swebench,
  title     = {{SWE}-bench: Can Language Models Resolve Real-World {GitHub} Issues?},
  author    = {Jimenez, Carlos E. and Yang, John and Wettig, Alexander and Yao, Shunyu and Pei, Kexin and Press, Ofir and Narasimhan, Karthik},
  booktitle = {International Conference on Learning Representations (ICLR)},
  year      = {2024},
  eprint    = {2310.06770},
  archivePrefix = {arXiv}
}

@inproceedings{liu2024agentbench,
  title     = {{AgentBench}: Evaluating {LLMs} as Agents},
  author    = {Liu, Xiao and Yu, Hao and Zhang, Hanchen and others},
  booktitle = {International Conference on Learning Representations (ICLR)},
  year      = {2024},
  eprint    = {2308.03688},
  archivePrefix = {arXiv}
}

@inproceedings{yang2023intercode,
  title     = {{InterCode}: Standardizing and Benchmarking Interactive Coding with Execution Feedback},
  author    = {Yang, John and Prabhakar, Akshara and Narasimhan, Karthik and Yao, Shunyu},
  booktitle = {Advances in Neural Information Processing Systems (NeurIPS), Datasets and Benchmarks Track},
  year      = {2023},
  eprint    = {2306.14898},
  archivePrefix = {arXiv}
}

@book{beyer2016sre,
  title     = {Site Reliability Engineering: How {Google} Runs Production Systems},
  author    = {Beyer, Betsy and Jones, Chris and Petoff, Jennifer and Murphy, Niall Richard},
  publisher = {O'Reilly Media},
  year      = {2016}
}

@inproceedings{greenblatt2024control,
  title     = {{AI} Control: Improving Safety Despite Intentional Subversion},
  author    = {Greenblatt, Ryan and Shlegeris, Buck and Sachan, Kshitij and Roger, Fabien},
  booktitle = {International Conference on Machine Learning (ICML)},
  year      = {2024},
  eprint    = {2312.06942},
  archivePrefix = {arXiv}
}

@inproceedings{ruan2024toolemu,
  title     = {Identifying the Risks of {LM} Agents with an {LM}-Emulated Sandbox},
  author    = {Ruan, Yangjun and Dong, Honghua and Wang, Andrew and Pitis, Silviu and Zhou, Yongchao and Ba, Jimmy and Dubois, Yann and Maddison, Chris J. and Hashimoto, Tatsunori},
  booktitle = {International Conference on Learning Representations (ICLR)},
  year      = {2024},
  eprint    = {2309.15817},
  archivePrefix = {arXiv}
}

@inproceedings{mozannar2020consistent,
  title     = {Consistent Estimators for Learning to Defer to an Expert},
  author    = {Mozannar, Hussein and Sontag, David},
  booktitle = {International Conference on Machine Learning (ICML)},
  year      = {2020},
  eprint    = {2006.01862},
  archivePrefix = {arXiv}
}

@inproceedings{xiong2024uncertainty,
  title     = {Can {LLMs} Express Their Uncertainty? An Empirical Evaluation of Confidence Elicitation in {LLMs}},
  author    = {Xiong, Miao and Hu, Zhiyuan and Lu, Xinyang and Li, Yifei and Fu, Jie and He, Junxian and Hooi, Bryan},
  booktitle = {International Conference on Learning Representations (ICLR)},
  year      = {2024},
  eprint    = {2306.13063},
  archivePrefix = {arXiv}
}

@article{sharma2023sycophancy,
  title   = {Towards Understanding Sycophancy in Language Models},
  author  = {Sharma, Mrinank and Tong, Meg and Korbak, Tomasz and others},
  journal = {arXiv preprint arXiv:2310.13548},
  year    = {2023}
}

@inproceedings{zheng2023judging,
  title     = {Judging {LLM}-as-a-Judge with {MT-Bench} and {Chatbot Arena}},
  author    = {Zheng, Lianmin and Chiang, Wei-Lin and Sheng, Ying and others},
  booktitle = {Advances in Neural Information Processing Systems (NeurIPS), Datasets and Benchmarks Track},
  year      = {2023},
  eprint    = {2306.05685},
  archivePrefix = {arXiv}
}

@article{tversky1974judgment,
  title   = {Judgment under Uncertainty: Heuristics and Biases},
  author  = {Tversky, Amos and Kahneman, Daniel},
  journal = {Science},
  volume  = {185},
  number  = {4157},
  pages   = {1124--1131},
  year    = {1974}
}

@article{saltzer1975protection,
  title   = {The Protection of Information in Computer Systems},
  author  = {Saltzer, Jerome H. and Schroeder, Michael D.},
  journal = {Proceedings of the IEEE},
  volume  = {63},
  number  = {9},
  pages   = {1278--1308},
  year    = {1975}
}

@article{openai2025gptoss,
  title   = {gpt-oss-120b \& gpt-oss-20b Model Card},
  author  = {{OpenAI}},
  journal = {arXiv preprint arXiv:2508.10925},
  year    = {2025}
}

@article{kephart2003vision,
  title={The vision of autonomic computing},
  volume={36},
  DOI={10.1109/mc.2003.1160055},
  number={1},
  journal={Computer},
  author={Kephart, J.O. and Chess, D.M.},
  year={2003},
  month=jan,
  pages={41--50}
}

@inproceedings{gottschlich2018pillars,
  title={The three pillars of machine programming},
  DOI={10.1145/3211346.3211355},
  booktitle={Proceedings of the 2nd ACM SIGPLAN International Workshop on Machine Learning and Programming Languages},
  author={Gottschlich, Justin and Solar-Lezama, Armando and Tatbul, Nesime and Carbin, Michael and Rinard, Martin and Barzilay, Regina and Amarasinghe, Saman and Tenenbaum, Joshua B. and Mattson, Tim},
  year={2018},
  month=jun,
  pages={69--80},
  collection={PLDI '18}
}

@inproceedings{schick2023toolformer,
  title={Toolformer: Language Models Can Teach Themselves to Use Tools},
  DOI={10.52202/075280-2997},
  booktitle={Advances in Neural Information Processing Systems 36},
  author={Schick, Timo and Dwivedi-Yu, Jane and Dessi, Roberto and Raileanu, Roberta and Lomeli, Maria and Hambro, Eric and Zettlemoyer, Luke and Cancedda, Nicola and Scialom, Thomas},
  year={2023},
  pages={68539--68551},
  collection={NeurIPS 2023}
}

@inproceedings{yang2024sweagent,
  title={SWE-agent: Agent-Computer Interfaces Enable Automated Software Engineering},
  DOI={10.52202/079017-1601},
  booktitle={Advances in Neural Information Processing Systems 37},
  author={Yang, John and Jimenez, Carlos and Wettig, Alexander and Lieret, Kilian and Yao, Shunyu and Narasimhan, Karthik and Press, Ofir},
  year={2024},
  pages={50528--50652},
  collection={NeurIPS 2024}
}

@inproceedings{ahmed2023recommending,
  title={Recommending Root-Cause and Mitigation Steps for Cloud Incidents using Large Language Models},
  DOI={10.1109/icse48619.2023.00149},
  booktitle={2023 IEEE/ACM 45th International Conference on Software Engineering (ICSE)},
  author={Ahmed, Toufique and Ghosh, Supriyo and Bansal, Chetan and Zimmermann, Thomas and Zhang, Xuchao and Rajmohan, Saravan},
  year={2023},
  month=may,
  pages={1737--1749}
}

@inproceedings{chen2024rcacopilot,
  title={Automatic Root Cause Analysis via Large Language Models for Cloud Incidents},
  DOI={10.1145/3627703.3629553},
  booktitle={Proceedings of the Nineteenth European Conference on Computer Systems},
  author={Chen, Yinfang and Xie, Huaibing and Ma, Minghua and Kang, Yu and Gao, Xin and Shi, Liu and Cao, Yunjie and Gao, Xuedong and Fan, Hao and Wen, Ming and Zeng, Jun and Ghosh, Supriyo and Zhang, Xuchao and Zhang, Chaoyun and Lin, Qingwei and Rajmohan, Saravan and Zhang, Dongmei and Xu, Tianyin},
  year={2024},
  month=apr,
  pages={674--688},
  collection={EuroSys '24}
}

@inproceedings{greshake2023indirect,
  title={Not What You've Signed Up For: Compromising Real-World LLM-Integrated Applications with Indirect Prompt Injection},
  DOI={10.1145/3605764.3623985},
  booktitle={Proceedings of the 16th ACM Workshop on Artificial Intelligence and Security},
  author={Greshake, Kai and Abdelnabi, Sahar and Mishra, Shailesh and Endres, Christoph and Holz, Thorsten and Fritz, Mario},
  year={2023},
  month=nov,
  pages={79--90},
  collection={CCS '23}
}

@inproceedings{gunawi2014bugs,
  title={What Bugs Live in the Cloud? A Study of 3000+ Issues in Cloud Systems},
  DOI={10.1145/2670979.2670986},
  booktitle={Proceedings of the ACM Symposium on Cloud Computing},
  author={Gunawi, Haryadi S. and Hao, Mingzhe and Leesatapornwongsa, Tanakorn and Patana-anake, Tiratat and Do, Thanh and Adityatama, Jeffry and Eliazar, Kurnia J. and Laksono, Agung and Lukman, Jeffrey F. and Martin, Vincentius and Satria, Anang D.},
  year={2014},
  month=nov,
  pages={1--14},
  collection={SOCC '14}
}

@inproceedings{gunawi2016outages,
  title={Why Does the Cloud Stop Computing?: Lessons from Hundreds of Service Outages},
  DOI={10.1145/2987550.2987583},
  booktitle={Proceedings of the Seventh ACM Symposium on Cloud Computing},
  author={Gunawi, Haryadi S. and Hao, Mingzhe and Suminto, Riza O. and Laksono, Agung and Satria, Anang D. and Adityatama, Jeffry and Eliazar, Kurnia J.},
  year={2016},
  month=oct,
  pages={1--16},
  collection={SoCC '16}
}

@inproceedings{verma2015borg,
  title={Large-scale cluster management at Google with Borg},
  DOI={10.1145/2741948.2741964},
  booktitle={Proceedings of the Tenth European Conference on Computer Systems},
  author={Verma, Abhishek and Pedrosa, Luis and Korupolu, Madhukar and Oppenheimer, David and Tune, Eric and Wilkes, John},
  year={2015},
  month=apr,
  pages={1--17},
  collection={EuroSys '15}
}

@inproceedings{kokolis2025reliability,
  title={Revisiting Reliability in Large-Scale Machine Learning Research Clusters},
  DOI={10.1109/hpca61900.2025.00096},
  booktitle={2025 IEEE International Symposium on High Performance Computer Architecture (HPCA)},
  author={Kokolis, Apostolos and Kuchnik, Michael and Hoffman, John and Kumar, Adithya and Malani, Parth and Ma, Faye and DeVito, Zachary and Sengupta, Shubho and Saladi, Kalyan and Wu, Carole-Jean},
  year={2025},
  month=mar,
  pages={1259--1274}
}

@article{notaro2021aiops,
  title={A Survey of AIOps Methods for Failure Management},
  volume={12},
  DOI={10.1145/3483424},
  number={6},
  journal={ACM Transactions on Intelligent Systems and Technology},
  author={Notaro, Paolo and Cardoso, Jorge and Gerndt, Michael},
  year={2021},
  month=nov,
  pages={1--45}
}

@inproceedings{xu2009console,
  title={Detecting large-scale system problems by mining console logs},
  DOI={10.1145/1629575.1629587},
  booktitle={Proceedings of the ACM SIGOPS 22nd symposium on Operating systems principles},
  author={Xu, Wei and Huang, Ling and Fox, Armando and Patterson, David and Jordan, Michael I.},
  year={2009},
  month=oct,
  pages={117--132},
  collection={SOSP09}
}

@inproceedings{du2017deeplog,
  title={DeepLog: Anomaly Detection and Diagnosis from System Logs through Deep Learning},
  DOI={10.1145/3133956.3134015},
  booktitle={Proceedings of the 2017 ACM SIGSAC Conference on Computer and Communications Security},
  author={Du, Min and Li, Feifei and Zheng, Guineng and Srikumar, Vivek},
  year={2017},
  month=oct,
  pages={1285--1298},
  collection={CCS '17}
}

@inproceedings{huang2017gray,
  title={Gray Failure: The Achilles' Heel of Cloud-Scale Systems},
  DOI={10.1145/3102980.3103005},
  booktitle={Proceedings of the 16th Workshop on Hot Topics in Operating Systems},
  author={Huang, Peng and Guo, Chuanxiong and Zhou, Lidong and Lorch, Jacob R. and Dang, Yingnong and Chintalapati, Murali and Yao, Randolph},
  year={2017},
  month=may,
  pages={150--155},
  collection={HotOS '17}
}

@article{legoues2012genprog,
  title={GenProg: A Generic Method for Automatic Software Repair},
  volume={38},
  DOI={10.1109/tse.2011.104},
  number={1},
  journal={IEEE Transactions on Software Engineering},
  author={Le Goues, Claire and Nguyen, ThanhVu and Forrest, Stephanie and Weimer, Westley},
  year={2012},
  month=jan,
  pages={54--72}
}

@inproceedings{xia2023apr,
  title={Automated Program Repair in the Era of Large Pre-trained Language Models},
  DOI={10.1109/icse48619.2023.00129},
  booktitle={2023 IEEE/ACM 45th International Conference on Software Engineering (ICSE)},
  author={Xia, Chunqiu Steven and Wei, Yuxiang and Zhang, Lingming},
  year={2023},
  month=may,
  pages={1482--1494}
}

@inproceedings{shinn2023reflexion,
  title={Reflexion: language agents with verbal reinforcement learning},
  DOI={10.52202/075280-0377},
  booktitle={Advances in Neural Information Processing Systems 36},
  author={Shinn, Noah and Cassano, Federico and Gopinath, Ashwin and Narasimhan, Karthik and Yao, Shunyu},
  year={2023},
  pages={8634--8652},
  collection={NeurIPS 2023}
}

@inproceedings{hasabnis2021controlflag,
  title={ControlFlag: a self-supervised idiosyncratic pattern detection system for software control structures},
  DOI={10.1145/3460945.3464954},
  booktitle={Proceedings of the 5th ACM SIGPLAN International Symposium on Machine Programming},
  author={Hasabnis, Niranjan and Gottschlich, Justin},
  year={2021},
  month=jun,
  pages={32--42},
  collection={PLDI '21}
}

@inproceedings{roy2024rca,
  title={Exploring LLM-Based Agents for Root Cause Analysis},
  DOI={10.1145/3663529.3663841},
  booktitle={Companion Proceedings of the 32nd ACM International Conference on the Foundations of Software Engineering},
  author={Roy, Devjeet and Zhang, Xuchao and Bhave, Rashi and Bansal, Chetan and Las-Casas, Pedro and Fonseca, Rodrigo and Rajmohan, Saravan},
  year={2024},
  month=jul,
  pages={208--219},
  collection={FSE '24}
}

@inproceedings{tang2015config,
  title={Holistic configuration management at Facebook},
  DOI={10.1145/2815400.2815401},
  booktitle={Proceedings of the 25th Symposium on Operating Systems Principles},
  author={Tang, Chunqiang and Kooburat, Thawan and Venkatachalam, Pradeep and Chander, Akshay and Wen, Zhe and Narayanan, Aravind and Dowell, Patrick and Karl, Robert},
  year={2015},
  month=oct,
  pages={328--343},
  collection={SOSP '15}
}

@article{burns2016borg,
  title={Borg, Omega, and Kubernetes},
  volume={59},
  DOI={10.1145/2890784},
  number={5},
  journal={Communications of the ACM},
  author={Burns, Brendan and Grant, Brian and Oppenheimer, David and Brewer, Eric and Wilkes, John},
  year={2016},
  month=apr,
  pages={50--57}
}

@article{cao2024linux,
  title={Managing Linux servers with LLM-based AI agents: An empirical evaluation with GPT4},
  volume={17},
  DOI={10.1016/j.mlwa.2024.100570},
  journal={Machine Learning with Applications},
  author={Cao, Charles and Wang, Feiyi and Lindley, Lisa and Wang, Zejiang},
  year={2024},
  month=sep,
  pages={100570}
}

@article{chen2024frugalgpt,
  title={{FrugalGPT}: How to Use Large Language Models While Reducing Cost and Improving Performance},
  author={Chen, Lingjiao and Zaharia, Matei and Zou, James},
  journal={Transactions on Machine Learning Research},
  year={2024}
}

@inproceedings{ong2025routellm,
  title={{RouteLLM}: Learning to Route {LLMs} from Preference Data},
  author={Ong, Isaac and Almahairi, Amjad and Wu, Vincent and Chiang, Wei-Lin and Wu, Tianhao and Gonzalez, Joseph E. and Kadous, M. Waleed and Stoica, Ion},
  booktitle={International Conference on Learning Representations (ICLR)},
  year={2025}
}

@inproceedings{du2024debate,
  title={Improving Factuality and Reasoning in Language Models through Multiagent Debate},
  author={Du, Yilun and Li, Shuang and Torralba, Antonio and Tenenbaum, Joshua B. and Mordatch, Igor},
  booktitle={Proceedings of the 41st International Conference on Machine Learning (ICML)},
  series={Proceedings of Machine Learning Research},
  volume={235},
  pages={11733--11763},
  year={2024}
}

@inproceedings{chen2025aiopslab,
  title={{AIOpsLab}: A Holistic Framework to Evaluate {AI} Agents for Enabling Autonomous Clouds},
  author={Chen, Yinfang and Shetty, Manish and Somashekar, Gagan and Ma, Minghua and Simmhan, Yogesh and Mace, Jonathan and Bansal, Chetan and Wang, Rujia and Rajmohan, Saravan},
  booktitle={Proceedings of the Eighth Conference on Machine Learning and Systems (MLSys)},
  year={2025}
}

@inproceedings{jeon2019gpu,
  title={Analysis of Large-Scale Multi-Tenant {GPU} Clusters for {DNN} Training Workloads},
  author={Jeon, Myeongjae and Venkataraman, Shivaram and Phanishayee, Amar and Qian, Junjie and Xiao, Wencong and Yang, Fan},
  booktitle={2019 USENIX Annual Technical Conference (USENIX ATC 19)},
  year={2019}
}

@inproceedings{hu2024characterization,
  title={Characterization of Large Language Model Development in the Datacenter},
  author={Hu, Qinghao and Ye, Zhisheng and Wang, Zerui and Wang, Guoteng and Zhang, Meng and Chen, Qiaoling and Sun, Peng and Lin, Dahua and Wang, Xiaolin and Luo, Yingwei and Wen, Yonggang and Zhang, Tianwei},
  booktitle={21st USENIX Symposium on Networked Systems Design and Implementation (NSDI 24)},
  year={2024}
}

@inproceedings{liu2024promptinjection,
  title={Formalizing and Benchmarking Prompt Injection Attacks and Defenses},
  author={Liu, Yupei and Jia, Yuqi and Geng, Runpeng and Jia, Jinyuan and Gong, Neil Zhenqiang},
  booktitle={33rd USENIX Security Symposium (USENIX Security 24)},
  year={2024}
}

@inproceedings{candea2003crashonly,
  title={Crash-Only Software},
  author={Candea, George and Fox, Armando},
  booktitle={9th Workshop on Hot Topics in Operating Systems (HotOS IX)},
  year={2003}
}

@inproceedings{candea2004microreboot,
  title={Microreboot -- A Technique for Cheap Recovery},
  author={Candea, George and Kawamoto, Shinichi and Fujiki, Yuichi and Friedman, Greg and Fox, Armando},
  booktitle={6th USENIX Symposium on Operating Systems Design and Implementation (OSDI 04)},
  year={2004}
}

@misc{ma2026odar,
  title={{ODAR}: Principled Adaptive Routing for {LLM} Reasoning via Active Inference},
  author={Ma, Siyuan and Gao, Bo and Jia, Xiaojun and Qin, Simeng and Li, Tianlin and Ma, Ke and Jia, Xiaoshuang and Ren, Wenqi and Liu, Yang},
  howpublished={arXiv:2602.23681},
  year={2026}
}

@misc{holmesgpt,
  title={{HolmesGPT}: Open-Source {AI} Agent for Incident Investigation},
  author={{Robusta}},
  howpublished={\url{https://github.com/robusta-dev/holmesgpt}},
  note={Accessed 3 Oct. 2026}
}

@incollection{shapley1953value,
  title     = {A Value for n-Person Games},
  author    = {Shapley, Lloyd S.},
  booktitle = {Contributions to the Theory of Games, Volume II},
  editor    = {Kuhn, Harold W. and Tucker, Albert W.},
  series    = {Annals of Mathematics Studies},
  number    = {28},
  pages     = {307--317},
  publisher = {Princeton University Press},
  year      = {1953}
}

@misc{groq2026openai,
  title        = {{OpenAI} Compatibility},
  author       = {{Groq}},
  howpublished = {\url{https://console.groq.com/docs/openai}},
  note         = {Accessed October 2026},
  year         = {2026}
}

@article{knight1986experimental,
  title   = {An Experimental Evaluation of the Assumption of Independence in Multiversion Programming},
  author  = {Knight, John C. and Leveson, Nancy G.},
  journal = {IEEE Transactions on Software Engineering},
  volume  = {SE-12},
  number  = {1},
  pages   = {96--109},
  year    = {1986}
}

@article{isard2007autopilot,
  title={Autopilot: automatic data center management},
  volume={41},
  DOI={10.1145/1243418.1243426},
  number={2},
  journal={ACM SIGOPS Operating Systems Review},
  author={Isard, Michael},
  year={2007},
  month=apr,
  pages={60--67}
}

@inproceedings{huang2024selfcorrect,
  title={Large Language Models Cannot Self-Correct Reasoning Yet},
  author={Huang, Jie and Chen, Xinyun and Mishra, Swaroop and Zheng, Huaixiu Steven and Yu, Adams Wei and Song, Xinying and Zhou, Denny},
  booktitle={International Conference on Learning Representations (ICLR)},
  year={2024}
}

@inproceedings{gatsi2025prometheus,
  author    = {Gatsi, T. and Makhoba, N. and
               Baloyi, X. and Hoosen, S.},
  title     = {Prometheus System Monitoring Stack},
  booktitle = {Proceedings of the 20th International
               Conference on Accelerator and Large
               Experimental Physics Control Systems
               (ICALEPCS'25)},
  year      = {2025},
  publisher = {JACoW Publishing},
  doi       = {10.18429/JACoW-ICALEPCS2025-THPD009}
}

@inproceedings{chen2025stratus,
  title={STRATUS: A Multi-agent System for Autonomous Reliability Engineering of Modern Clouds},
  DOI={10.52202/085713-1671},
  booktitle={Advances in Neural Information Processing Systems 38},
  author={Chen, Yinfang and Pan, Jiaqi and Clark, Jackson and Su, Yiming and Zheutlin, Noah and Bhavya, Bhavya and Arora, Rohan R. and Deng, Yu and Jha, Saurabh and Xu, Tianyin},
  year={2025},
  pages={55835--55881},
  collection={NeurIPS 2025}
}

@inproceedings{perez2023discovering,
  title     = {Discovering Language Model Behaviors with Model-Written Evaluations},
  author    = {Perez, Ethan and Ringer, Sam and Luko{\v{s}}i{\=u}t{\.e}, Kamil{\.e} and others},
  booktitle = {Findings of the Association for Computational Linguistics: ACL},
  year      = {2023},
  eprint    = {2212.09251},
  archivePrefix = {arXiv}
}

@inproceedings{wang2023selfconsistency,
  title     = {Self-Consistency Improves Chain of Thought Reasoning in Language Models},
  author    = {Wang, Xuezhi and Wei, Jason and Schuurmans, Dale and Le, Quoc and Chi, Ed and Narang, Sharan and Chowdhery, Aakanksha and Zhou, Denny},
  booktitle = {International Conference on Learning Representations (ICLR)},
  year      = {2023},
  eprint    = {2203.11171},
  archivePrefix = {arXiv}
}

@misc{groq2026ratelimits,
  title        = {Rate Limits},
  author       = {{Groq}},
  howpublished = {\url{https://console.groq.com/docs/rate-limits}},
  note         = {Accessed October 2026},
  year         = {2026}
}

\appendix

\end{document}